\documentclass[runningheads]{llncs}

\usepackage{graphicx}
\usepackage{listings}
\usepackage{xcolor}
\usepackage{booktabs}
\usepackage{tikz}
\usetikzlibrary{arrows.meta,positioning}
\usepackage{float}
\usepackage{amsmath}
\usepackage{hyperref}
\usepackage[most]{tcolorbox}
\usepackage{orcidlink}
\hypersetup{hidelinks}

\DeclareFontFamily{OMS}{lmtt}{}
\DeclareFontShape{OMS}{lmtt}{m}{n}
  {<->ssub*cmsy/m/n}{}

\newtcolorbox{promptbox}[1]{
    colback=gray!4,
    colframe=black!60,
    boxrule=0.6pt,
    arc=2mm,
    title=\textbf{#1},
    fonttitle=\small,
    fontupper=\small,
    breakable
}

\newcommand{\keywords}[1]{%
  \par\medskip
  \noindent\textbf{Keywords:} #1
}

\title{MatScout: Evidence-Grounded Materials Property Extraction from Scientific Literature}

\titlerunning{MatScout: Evidence-Grounded Materials Property Extraction}

\author{
\begin{tabular}[t]{c}
Ehsan Qader\,\orcidlink{0009-0003-8975-6559}\\
{\small\texttt{eqader@hse.ru}}
\end{tabular}
\qquad
\begin{tabular}[t]{c}
Mikhail Lazarev\,\orcidlink{0000-0003-2252-625X}
\thanks{Corresponding author.}\\
{\small\texttt{mvlazarev@hse.ru}}
\end{tabular}
}

\authorrunning{E. Qader and M. Lazarev}

\institute{HSE University, Moscow, Russia}
\date{}

\begin{document}

\maketitle

\begin{abstract}

We present MatScout, an evidence-grounded framework for retrieving and
extracting quantitative materials properties from scientific literature.
MatScout separates evidence acquisition, schema-guided extraction,
aggregation, validation, and targeted repair, enabling retrieval and extraction
performance to be evaluated independently. We evaluate property extraction on
22 manually curated bulk and two-dimensional materials using 14-property
schemas, and separately evaluate Search Agent ranking on a manually judged
literature-retrieval benchmark using X2DB-selected materials. The retrieval
benchmark comprises 12 material--property queries and 120 judged candidate
documents, achieving Hit@1 of 0.917, Hit@5 of 1.000, MRR of 0.958, and
nDCG@10 of 0.915. A repair ablation increases property coverage from 50.0\%
to 61.9\%. In the full extraction benchmark, Manual + Repair achieves 88.3\%
coverage and 56.8\% numerical accuracy, compared with 67.2\% and 49.8\%
for GPT-5.6. Method-specific computational-reference comparisons further show
that numerical agreement depends on scientific context. Overall, the results
show that strong retrieval and increased schema completeness do not necessarily
guarantee numerically reliable extraction, motivating separate evaluation of
retrieval, extraction, and repair.


\end{abstract}

\section{Introduction}
\label{sec:introduction}

Extracting structured materials properties from scientific literature is
important for materials informatics, scientific database construction, and
data-driven materials discovery. Although large amounts of experimental and
computational data are reported in research articles, they remain distributed
across unstructured text, tables, and heterogeneous document layouts.
Automated extraction is further complicated by differences in units,
material dimensionality, computational methods, and experimental conditions.

Domain-specific language models have substantially improved scientific
information extraction. MatSciBERT demonstrated the effectiveness of
domain-adapted language models for materials-science text
\cite{matscibert2022}, while LLM-based approaches such as ChatExtract enable
flexible extraction with conversational verification
\cite{chatextract2024}. Other systems extend materials information extraction
toward full-document and retrieval-augmented workflows
\cite{eunomia2023,materials_rag2025}, while recent work investigates
structured and agentic extraction pipelines
\cite{knowmat2025,comproscanner2025}.

However, literature-to-database construction involves more than extraction
alone. Relevant evidence must first be discovered and accessed before values
can be extracted, associated with the correct properties and conditions,
aggregated across documents, and validated. Failures in evidence acquisition
are therefore distinct from failures to extract information from an available
document.

This distinction is particularly important because \emph{completeness does
not necessarily imply correctness}. Broader evidence acquisition or
post-extraction repair may populate additional schema fields without improving
the reliability of the resulting numerical values. Evaluating only final
schema coverage can therefore obscure where a literature-mining pipeline
succeeds or fails.

We present \textbf{MatScout}, an evidence-grounded framework that separates
evidence acquisition, schema-guided LLM extraction, material-level
aggregation, deterministic validation, and targeted repair. MatScout uses
separate 14-property schemas for bulk and two-dimensional (2D) materials.
We evaluate extraction coverage and numerical accuracy on 22 manually curated
materials, evaluate Search Agent ranking independently using manually judged
literature candidates, perform a targeted repair ablation, and compare
selected predictions with method-specific computational references for
X2DB-selected materials. This design allows retrieval quality, structural
completeness, and numerical reliability to be examined separately.

Our main contributions are:
\begin{itemize}
    \item an evidence-grounded, schema-driven framework separating literature
    retrieval, structured extraction, validation, and targeted repair;

    \item a multi-level evaluation of retrieval quality, property coverage,
    numerical accuracy, and the contribution of targeted repair; and

    \item empirical evidence that strong retrieval and increased schema
    completeness do not necessarily translate into reliable numerical
    extraction.
\end{itemize}

\section{Related Work}
\label{sec:related_work}

\subsection{Materials NLP and Structured Extraction}

Materials information extraction has progressed from domain-specific models
for named-entity recognition and relation extraction toward general-purpose
LLMs capable of schema-guided structured generation. ChatExtract combines
conversational prompting with verification for materials-property extraction
\cite{chatextract2024}, while general-purpose LLMs have been compared with
conventional NLP approaches for extracting experimental materials information
\cite{foppiano2024}. LLM-based systems have also been applied to structured
extraction of synthesis information, materials properties, and
composition--property relations
\cite{reticular_llm2024,matablegpt2024}. These approaches demonstrate the
flexibility of prompt-based extraction while emphasizing the importance of
structured outputs and scientific verification.

\subsection{Agentic Literature Mining and Validation}

Recent systems increasingly formulate literature mining as a multi-stage
workflow. EUNOMIA applies agent-based processing to scientific literature
\cite{eunomia2023}, while KnowMat combines iterative extraction,
schema-aligned generation, evaluation, and correction
\cite{knowmat2025}. ComProScanner similarly uses dedicated extraction and
validation stages for composition--property information
\cite{comproscanner2025}. Retrieval-augmented approaches additionally
identify relevant evidence before extraction
\cite{materials_rag2025}, and source-tracked systems retain provenance linking
extracted claims to the underlying literature
\cite{source_tracked2025}.

These studies motivate decomposition, grounding, and iterative validation,
but additional pipeline stages do not by themselves guarantee scientific
reliability. MatScout therefore focuses on evaluating the stages separately:
literature ranking is assessed independently from downstream extraction,
property coverage is distinguished from numerical agreement, and targeted
repair is evaluated as a separate intervention. This design makes it possible
to determine whether an apparent improvement reflects better evidence
retrieval, greater schema completeness, or more reliable extracted values.

\section{MatScout Framework}
\label{sec:framework}

\subsection{System Overview}

MatScout is a modular literature-to-structured-data framework for extracting
quantitative materials properties from scientific publications. The pipeline
separates evidence acquisition from downstream extraction and refinement,
allowing retrieval and post-extraction processing to be evaluated
independently.

As illustrated in Fig.~\ref{fig:matscout_framework}, the framework consists
of four stages: (1) evidence acquisition, (2) schema-guided extraction,
(3) aggregation and deterministic validation, and (4) targeted repair.
Evidence is obtained either from manually curated papers or through the
MatScout Search Agent and is subsequently processed using the same structured
extraction workflow.

% ---------- MatScout framework figure ----------
\definecolor{inputblue}{RGB}{225,238,250}
\definecolor{processgray}{RGB}{242,242,242}
\definecolor{outputgreen}{RGB}{226,242,226}
\definecolor{evalorange}{RGB}{255,239,218}

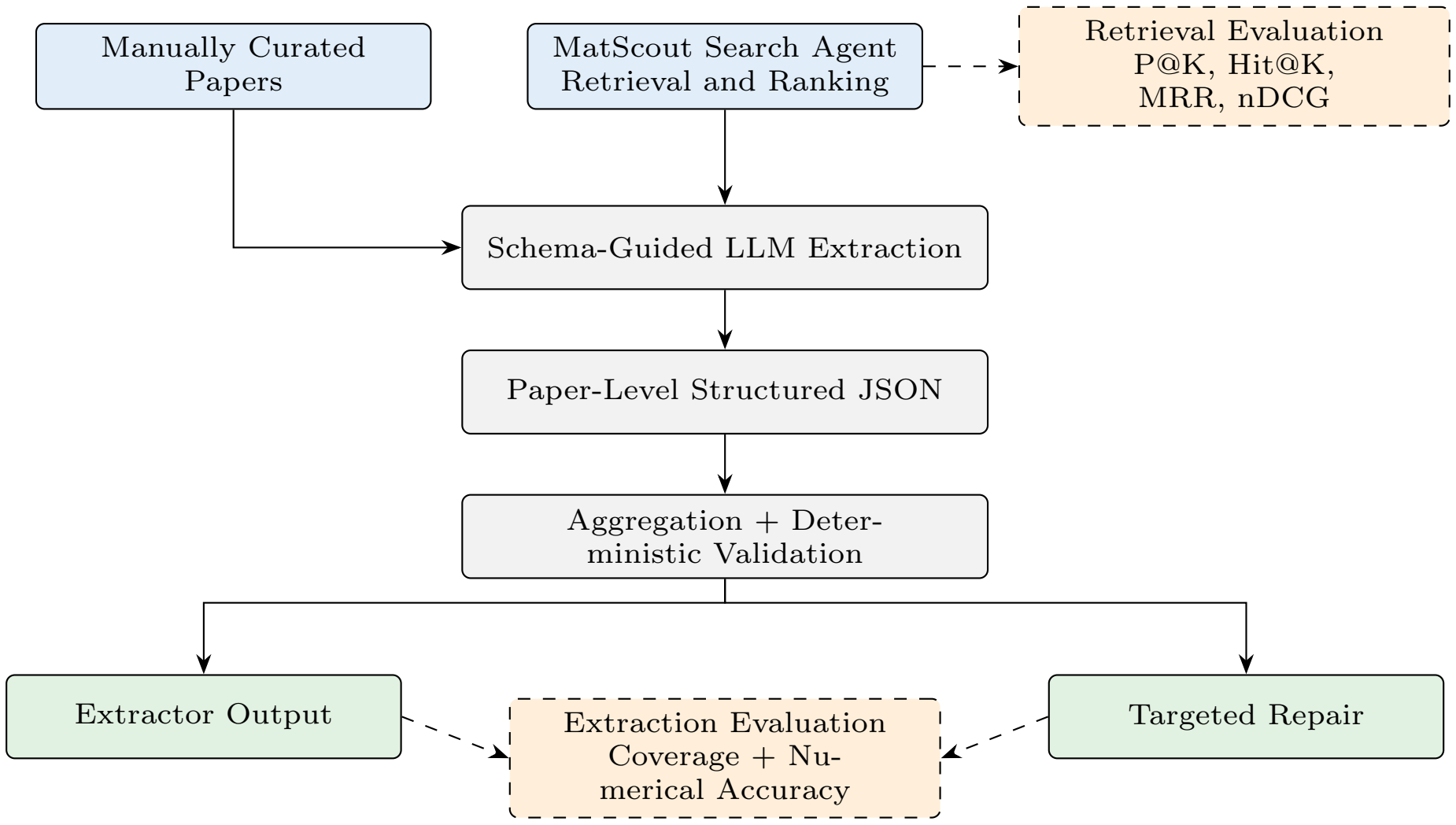
\begin{figure}[!t]
\centering

\begin{tikzpicture}[
node distance=5mm and 8mm,
inputbox/.style={
    draw,
    fill=inputblue,
    rounded corners=2pt,
    align=center,
    minimum height=7mm,
    text width=31mm,
    font=\scriptsize
},
processbox/.style={
    draw,
    fill=processgray,
    rounded corners=2pt,
    align=center,
    minimum height=7mm,
    text width=42mm,
    font=\scriptsize
},
outputbox/.style={
    draw,
    fill=outputgreen,
    rounded corners=2pt,
    align=center,
    minimum height=7mm,
    text width=31mm,
    font=\scriptsize
},
evalbox/.style={
    draw,
    dashed,
    fill=evalorange,
    rounded corners=2pt,
    align=center,
    minimum height=7mm,
    text width=34mm,
    font=\scriptsize
},
flow/.style={
    ->,
    >=Stealth,
    thin
},
evalflow/.style={
    ->,
    >=Stealth,
    thin,
    dashed
}
]

% Top row
\node[inputbox] (manual)
{Manually Curated\\Papers};

\node[inputbox, right=8mm of manual] (search)
{MatScout Search Agent\\Retrieval and Ranking};

\node[evalbox, right=8mm of search] (retrieval)
{Retrieval Evaluation\\P@K, Hit@K, MRR, nDCG};

% Main pipeline
\node[processbox, below=8mm of search] (extract)
{Schema-Guided LLM Extraction};

\node[processbox, below=5mm of extract] (json)
{Paper-Level Structured JSON};

\node[processbox, below=5mm of json] (validation)
{Aggregation + Deterministic Validation};

% Bottom row
\node[outputbox, below left=8mm and 5mm of validation] (extractor)
{Extractor Output};

\node[outputbox, below right=8mm and 5mm of validation] (repair)
{Targeted Repair};

\node[evalbox, below=10mm of validation] (evaluation)
{Extraction Evaluation\\Coverage + Numerical Accuracy};

% Arrows
\draw[flow] (manual.south) |- (extract.west);
\draw[flow] (search.south) -- (extract.north);

\draw[evalflow] (search.east) -- (retrieval.west);

\draw[flow] (extract.south) -- (json.north);
\draw[flow] (json.south) -- (validation.north);

\draw[flow]
(validation.south) -- ++(0,-2mm) -| (extractor.north);

\draw[flow]
(validation.south) -- ++(0,-2mm) -| (repair.north);

\draw[evalflow]
(extractor.east) -- (evaluation.west);

\draw[evalflow]
(repair.west) -- (evaluation.east);

\end{tikzpicture}

\caption{MatScout evaluation framework. Manually curated and automatically
retrieved papers provide alternative evidence sources to the same extraction
pipeline. Retrieval quality is evaluated separately from extraction coverage
and numerical accuracy.}
\label{fig:matscout_framework}

\end{figure}

\subsection{Evidence Acquisition and Search}

MatScout supports two evidence-acquisition conditions. In the
\textbf{manual condition}, material-specific scientific papers are selected
before extraction and provide a controlled evidence set. In the
\textbf{automated condition}, the Search Agent retrieves candidate
publications through the Semantic Scholar Graph API and the OpenAlex API.
For each target material and property, the agent constructs property-oriented
search queries and combines the returned metadata into a common candidate
set. Query construction and ranking are deterministic and do not use an LLM.
Candidates are ranked using material/property relevance and metadata signals,
including 2D-context terms where applicable, citation information, and
full-text availability.

Evidence acquisition is treated as a separate component of the system rather
than being conflated with extraction performance. Search results can therefore
be evaluated directly using manually judged relevance labels and standard
ranking metrics, while downstream extraction is evaluated independently on the
documents made available to the extractor.

\subsection{Schema-Guided Extraction and Aggregation}

The extraction stage uses \texttt{Qwen2.5-72B-Instruct} as the underlying
instruction-tuned LLM. Each available scientific document is processed
independently together with the target material and the corresponding bulk or
2D property schema. The model produces a structured JSON prediction and is
instructed to report only information supported by the supplied evidence,
preserve reported units and conditions, and leave unsupported properties
unresolved.

Paper-level predictions are retained separately and subsequently aggregated
into a material-level record. This allows information distributed across
multiple publications to contribute to the same material representation while
preserving paper-level provenance for inspection.

\subsection{Validation and Targeted Repair}

Targeted repair uses the same \texttt{Qwen2.5-72B-Instruct} model as the
first-pass extractor, but with a repair-specific prompt restricted to
unresolved or structurally incomplete fields. The aggregated prediction is checked by a deterministic schema validator to
identify unresolved or structurally incomplete fields. The validator does not
generate scientific values; its output instead identifies fields requiring
further examination.

Targeted repair operates after aggregation and validation. The repair model
receives the current prediction, schema, validation information, and available
source evidence and attempts to recover unresolved fields supported by that
evidence. Extractor-only and repaired outputs are retained separately, allowing
the contribution of repair to be evaluated directly.

Because increased structural completeness does not necessarily imply improved
scientific correctness, the evaluation considers property coverage and
numerical agreement separately.

\section{Materials Property Schema and Prompt Design}
\label{sec:schema}

MatScout uses predefined JSON schemas as a common interface between
extraction, aggregation, validation, repair, and evaluation. Separate schemas
are defined for bulk and two-dimensional (2D) materials, each containing 14
target property categories. Property records may contain numerical values,
units, and relevant contextual information such as temperature, wavelength,
or experimental or computational conditions. When supporting evidence cannot
be identified, the corresponding property remains unresolved rather than
being inferred.

\subsection{Bulk and 2D Property Schemas}

The bulk schema covers \emph{band-gap energy, static and high-frequency
permittivity, refractive index, absorption coefficient, DC electrical
conductivity, density, melting temperature, decomposition temperature,
elastic tensor, hardness, thermal conductivity, heat capacity}, and
\emph{linear thermal expansion}.

The 2D schema contains \emph{number of layers, effective thickness,
band-gap energy, static and high-frequency permittivity, refractive index,
absorption coefficient, DC electrical conductivity, areal mass density,
decomposition temperature, 2D Young's modulus, thermal conductivity, heat
capacity}, and \emph{linear thermal expansion}. Compared with the bulk schema,
it explicitly represents layer count and effective thickness, replaces bulk
density with areal mass density, and uses a 2D representation of Young's
modulus.

Using fixed schemas ensures that all experimental conditions share the same
target representation and enables deterministic identification of unresolved
or incomplete properties before repair.

\subsection{Schema-Guided Extraction and Repair Prompts}

The extraction and repair stages use separate evidence-constrained prompts.
For each paper, the extractor receives the target material, the corresponding
bulk or 2D schema, and the available document evidence. It is instructed to
extract only supported information, map reported values to schema properties,
preserve units and relevant conditions, leave unsupported properties
unresolved, and return valid schema-conforming JSON. Documents are processed
independently before their paper-level records are aggregated.

The extraction instruction can be summarized as follows:

\begin{quote}\small
\textbf{Extractor:} Given a target material, property schema, and scientific
document, extract only supported property information. Preserve reported
values, units, and conditions; do not infer unsupported values; and return
valid JSON conforming to the supplied schema.
\end{quote}

After aggregation, deterministic validation identifies unresolved or
incomplete fields. The repair stage receives the current material-level
record, validation report, schema, and available evidence. Rather than
regenerating the complete record, it targets identified gaps while preserving
existing valid information.

\begin{quote}\small
\textbf{Repair:} Given an existing material record, validation report,
property schema, and supporting evidence, repair unresolved or incomplete
fields only when evidence is available. Preserve valid existing information,
avoid unsupported inference, and return schema-conforming JSON.
\end{quote}

Pre- and post-repair records are retained separately, allowing the contribution
of targeted repair to be evaluated directly. Full prompt templates and schema
definitions are provided with the implementation.

\section{Experimental Setup}
\label{sec:experiments}

\subsection{Benchmark and Experimental Conditions}

The extraction benchmark contains 22 manually curated materials: 12 bulk
materials (4H-SiC, BaTiO$_3$, Bi$_2$Te$_3$, Cu$_2$O, GaAs, GaN, Ge, LLZO,
sapphire, Si, TiO$_2$, and ZnO) and ten 2D materials (CrCl$_3$, GaSe,
graphene, h-BN, InSe, MoS$_2$, MoSe$_2$, NbSe$_2$, WS$_2$, and WSe$_2$).
Each material has a manually curated ground-truth JSON record following the
corresponding 14-property schema. Ground truth is used only for evaluation and
is not supplied to the extraction pipeline.

Three final extraction conditions are compared: \textbf{Manual + Repair},
where MatScout processes manually curated papers followed by validation and
targeted repair; \textbf{Search + Repair}, where evidence is acquired by the
Search Agent before the same downstream processing; and \textbf{GPT-5.6}, an
external reference condition. Pre-repair extractor outputs are retained for
the repair ablation and completeness analysis.

Manual + Repair and GPT-5.6 contain outputs for all 22 materials, whereas
Search + Repair contains 19. No final Search-Agent outputs were available for
NbSe$_2$, WS$_2$, and WSe$_2$; these missing executions are not imputed as
zero-performance observations. The number of evaluated materials is therefore
reported with aggregate results.

\subsection{Coverage and Numerical Evaluation}

Coverage is the fraction of the 14 target properties containing informative
content:
\[
C_m = \frac{N_{\mathrm{populated},m}}{14}.
\]
Source metadata alone does not count as populated content. We report aggregate
coverage and property-level completeness separately for bulk and 2D schemas.

Numerical correctness is evaluated by comparing corresponding numeric fields
in predicted and ground-truth records. A prediction is counted as correct when
its relative error is at most 10\%:
\[
\epsilon(x,\hat{x}) =
\frac{|\hat{x}-x|}{|x|} \leq 0.10,
\]
with absolute error used when the reference value is zero. For numeric arrays,
corresponding elements are compared and their relative errors are averaged.
Pooled numerical accuracy is
\[
A_{\mathrm{num}} =
\frac{N_{\mathrm{correct}}}{N_{\mathrm{numeric}}},
\]
where missing predicted numeric fields remain incorrect observations. We
report the number of evaluated numeric fields together with accuracy and use
median relative error as the principal error summary.

\subsection{Additional Evaluation Tasks}

Search-Agent ranking is evaluated independently using a manually judged set
of four X2DB-selected materials (HfS$_2$, PtS$_2$, PtSe$_2$, and ZrS$_2$),
with three property queries per material and ten judged candidates per query,
giving 12 queries and 120 relevance judgments. We report Precision@K, Hit@K,
MRR, and nDCG@10. Ag is retained in the extraction and repair experiments but
excluded from ranking evaluation because its retrieved candidates did not
represent the intended 2D-material retrieval task. X2DB is used for material
selection in this evaluation \cite{akhound2026x2db}.

To separate retrieval from downstream failures, we distinguish paper
discovery, full-text accessibility, PDF parsing, and claim extraction. A
relevant paper was discovered for all 12 retrieval queries; however, the
retained benchmark artifacts contain search results and relevance annotations
rather than downloaded PDFs or parsed text. The remaining stages are therefore
reported as \emph{not measured}. Likewise, because no Search-Agent artifacts
were available for NbSe$_2$, WS$_2$, or WSe$_2$ in the original benchmark,
their missing outputs are classified as unavailable/not executed rather than
assigned to an unsupported failure stage.

Finally, a targeted three-material ablation compares schema coverage before
and after repair using the same upstream evidence. For an external numerical
check, selected predictions for X2DB-selected materials are compared with
method-specific computational band-gap references, retaining PBE and HSE06
values separately rather than averaging them.

\section{Results}
\label{sec:results}

\subsection{Overall Extraction Performance}

Table~\ref{tab:final_benchmark} summarizes the final extraction benchmark.
Manual + Repair achieves the highest mean property coverage (88.3\%) and
numerical accuracy (56.8\%). GPT-5.6 reaches 67.2\% coverage and 49.8\%
numerical accuracy, whereas Search + Repair obtains similar coverage (66.9\%)
but substantially lower numerical accuracy (23.5\%).

\begin{table}[H]
\centering
\caption{Final extraction benchmark. Numerical accuracy uses a 10\%
relative-error tolerance.}
\label{tab:final_benchmark}
\small
\setlength{\tabcolsep}{5pt}
\begin{tabular}{lrrrr}
\hline
\textbf{Method} & \textbf{$N$} & \textbf{Cov.} &
\textbf{Num. Acc.} & \textbf{Med. Err.} \\
\hline
Manual + Repair & 22 & \textbf{88.3\%} & \textbf{56.8\%} & \textbf{0.0\%} \\
Search + Repair & 19 & 66.9\% & 23.5\% & 26.6\% \\
GPT-5.6         & 22 & 67.2\% & 49.8\% & 2.6\% \\
\hline
\end{tabular}
\end{table}

\begin{figure}[H]
\centering
\includegraphics[width=0.90\linewidth]
{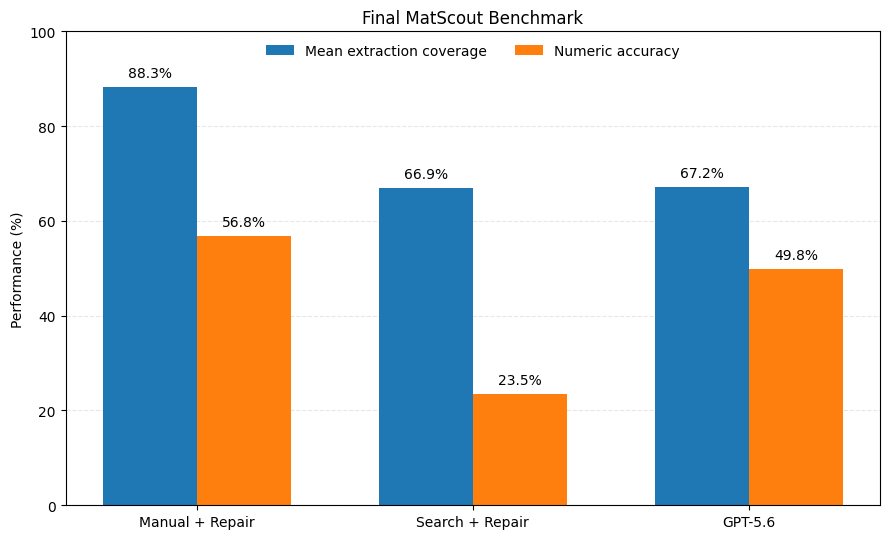}
\caption{Mean extraction coverage and pooled numerical accuracy in the final
benchmark.}
\label{fig:final_benchmark}
\end{figure}

The results highlight an important distinction between completeness and
numerical reliability. Search + Repair and GPT-5.6 achieve almost identical
mean coverage (66.9\% and 67.2\%), yet GPT-5.6 obtains more than twice the
numerical accuracy (49.8\% versus 23.5\%). Conversely, Manual + Repair
combines substantially greater coverage with the highest numerical accuracy.

Repair also substantially increases schema completion. In the manual
pipeline, mean coverage increases from 52.6\% before repair to 88.3\% after
repair, a gain of 35.7 percentage points. Under automatically retrieved
evidence, coverage increases from 36.8\% to 66.9\%, a gain of 30.1 points.
Thus, repair increases completeness under both evidence conditions, while the
lower numerical accuracy of Search + Repair shows that greater completeness
does not necessarily imply greater numerical reliability.

\subsection{Property-Level and Repair Analysis}

Property-level analysis reveals substantial variation hidden by aggregate
coverage. Averaged across the 14 bulk properties, completeness is 93.5\% for
Manual + Repair, 68.5\% for Search + Repair, and 72.0\% for GPT-5.6. For the
2D schema, the corresponding values are 82.1\%, 64.3\%, and 61.4\%.
Manual + Repair therefore provides the broadest property coverage in both
material classes.

\begin{figure}[t]
\centering
\includegraphics[width=\linewidth]
{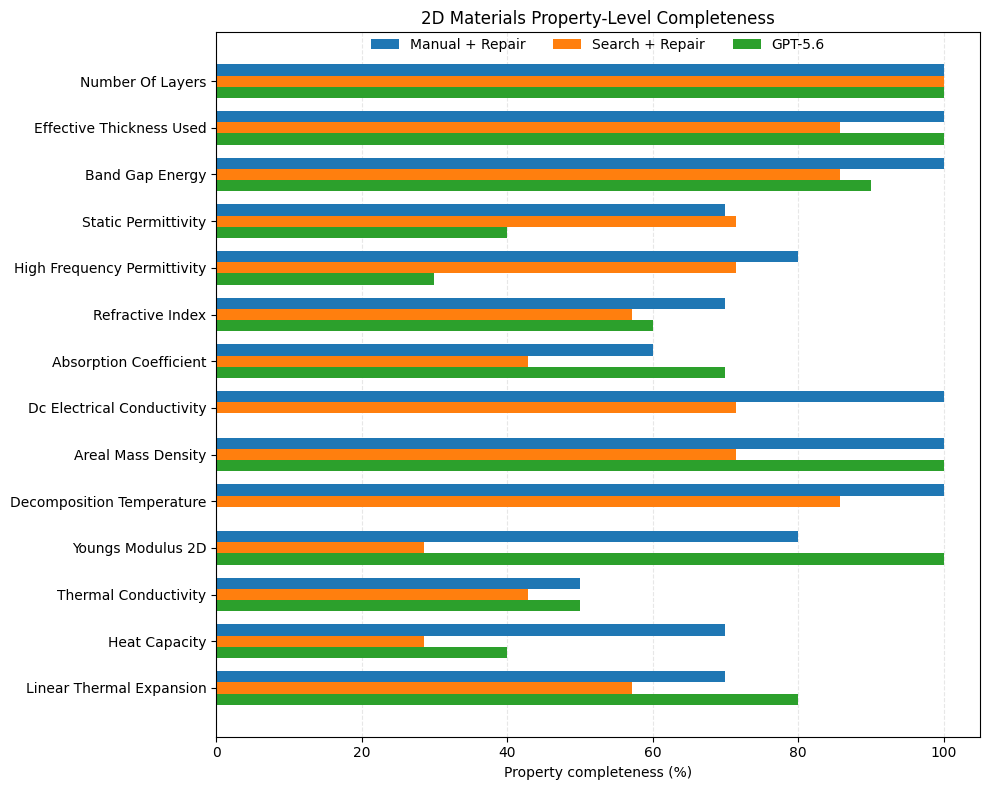}
\caption{Property-level completeness for 2D materials. Different property
types exhibit substantial variation across evidence and extraction
conditions.}
\label{fig:property_2d}
\end{figure}

The differences are property dependent rather than uniform. Several core
properties, including band-gap energy, are populated consistently across
methods, whereas electrical, mechanical, thermal, and decomposition
properties show larger differences. This supports property-level evaluation
rather than relying exclusively on aggregate coverage.

A targeted repair ablation further isolates the contribution of repair.
Across three evaluated materials (42 property slots), the extractor populates
21 properties before repair and 26 after repair, increasing coverage from
50.0\% to 61.9\% (+11.9 percentage points). Five previously unresolved
properties are populated after repair and no populated properties are lost.
The gain is material dependent: Ag improves by 14.3 points, PtSe$_2$ by
21.4 points, while PtS$_2$ remains unchanged. Manual inspection of the added
fields further shows that increased structural completeness does not by itself
guarantee correct evidence attribution. Repair can therefore increase schema
coverage, but repaired claims must still be evaluated for numerical
correctness and provenance.

\subsection{Search-Agent Retrieval Quality}

Retrieval is evaluated independently on 12 material--property queries covering
four materials and three target properties, with ten manually judged candidate
documents per query (120 relevance judgments, including 78 relevant
documents). A random-ranking baseline is obtained by randomly ordering the
same judged candidate sets.

\begin{table}[t]
\centering
\caption{Search-Agent ranking performance compared with random ranking on the
manually judged retrieval benchmark.}
\label{tab:retrieval}
\small
\setlength{\tabcolsep}{4pt}
\begin{tabular}{lrrrrrr}
\hline
\textbf{Method} &
\textbf{P@1} &
\textbf{P@5} &
\textbf{P@10} &
\textbf{Hit@1} &
\textbf{MRR} &
\textbf{nDCG@10} \\
\hline
Search Agent &
\textbf{0.917} &
\textbf{0.733} &
0.650 &
\textbf{0.917} &
\textbf{0.958} &
\textbf{0.915} \\
Random ranking &
0.651 &
0.650 &
0.650 &
0.651 &
0.787 &
0.834 \\
\hline
\end{tabular}
\end{table}

The Search Agent retrieves a relevant document at rank one for 91.7\% of
queries, with MRR of 0.958 and nDCG@10 of 0.915. Hit@5 reaches 1.0, meaning
that every evaluated query contains at least one relevant document among the
first five results. Compared with random ordering, the Search Agent improves
Hit@1 from 0.651 to 0.917 and MRR from 0.787 to 0.958, demonstrating stronger
early ranking.

Strong retrieval does not, however, guarantee reliable downstream extraction.
Despite these retrieval scores, Search + Repair achieves only 23.5\%
numerical accuracy. Retrieval and structured extraction should therefore be
evaluated separately, since document access, evidence selection, extraction,
aggregation, and repair remain distinct potential failure points.

\subsection{External Computational-Reference Comparison}

As an external numerical check, MatScout band-gap predictions for four
X2DB-selected materials were compared against method-specific computational
references. PBE and HSE06 values were retained separately because calculated
band gaps depend on the electronic-structure method and do not represent a
single ground-truth value.

The mean absolute error was 0.475~eV relative to HSE06 and 0.534~eV relative
to PBE. Under the 10\% tolerance, agreement was 50\% (2/4) for HSE06 and
25\% (1/4) for PBE. HfS$_2$ and ZrS$_2$ agreed with their HSE06 references,
whereas PtS$_2$ agreed with PBE. PtSe$_2$ showed the largest discrepancy.
These results demonstrate that numerical agreement depends on the reference
condition and that computational provenance should be retained during
evaluation.

\section{Conclusion and Future Work}

We presented \textbf{MatScout}, an evidence-grounded framework for structured
materials-property extraction that separates literature retrieval, extraction,
aggregation, validation, and targeted repair. This design enables individual
pipeline stages to be evaluated separately rather than treating
literature-to-database construction as a single end-to-end task.

On the 22-material benchmark, Manual + Repair achieved the highest property
coverage (88.3\%) and numerical accuracy (56.8\%). Repair substantially
increased schema completeness, while automatically retrieved evidence showed
that greater coverage does not necessarily imply greater numerical
reliability. In the targeted ablation, repair increased coverage from 50.0\%
to 61.9\%, recovering five previously unresolved properties without removing
populated fields. Independently, the Search Agent achieved strong ranking
performance (MRR = 0.958, nDCG@10 = 0.915), demonstrating that successful
literature retrieval does not guarantee correct downstream property
extraction. Comparison with X2DB-linked computational references further
showed that numerical agreement depends on the reference method, emphasizing
the importance of retaining scientific provenance and computational
conditions.

Overall, the results show that reliable literature-to-database systems should
not be evaluated solely by the number of populated properties. Evidence
acquisition, structural completeness, numerical correctness, and
post-extraction refinement should be considered separately and jointly.
In particular, successful retrieval and increased schema coverage can coexist
with incorrect or contextually mismatched numerical values.

Future work will extend the manually judged retrieval and claim-level
benchmarks, explicitly evaluate document discovery, full-text access, parsing,
and claim extraction, and incorporate units and experimental or computational
conditions into correctness assessment. Larger material sets and more
condition-specific queries will be needed to determine how well the observed
coverage--accuracy trade-off generalizes. Finally, moving MatScout toward a
production literature-mining system will require robust provenance tracking,
document-access handling, inference-cost and latency evaluation, and
quality-control mechanisms for continuously updating structured
materials-property records.

\bibliographystyle{splncs04}
\bibliography{references}
\end{document}